\documentclass[preprint,12pt,numbers,sort&compress]{elsarticle}
\usepackage{amsmath,amssymb,graphicx,booktabs,adjustbox}
\usepackage{hyperref}
\hypersetup{colorlinks=true,linkcolor=black,citecolor=black,urlcolor=blue}
\journal{Physics Letters B}
\begin{document}
\begin{frontmatter}
\title{Identical orbital distributions, distinct spin correlations: a test of cold nuclear fission}
\author[vsu]{D. E. Lyubashevsky}\corref{cor1}
\ead{dima_physicist@mail.ru}
\author[vsu]{J. D. Shcherbina}
\author[vsu,jinr]{A. C. Perez Moreno}
\cortext[cor1]{Corresponding author.}
\address[vsu]{Department of Nuclear Physics, Voronezh State University, Voronezh 394006, Russian Federation}
\address[jinr]{Frank Laboratory of Neutron Physics, Joint Institute for Nuclear Research, Dubna 141980, Russian Federation}
\begin{abstract}
The relative orbital angular momentum of primary fission fragments constrains the sum of their intrinsic spins but does not determine the fluctuations that redistribute spin between the fragments. We derive an orbital-conditioned diagnostic of these fluctuations for coupled zero-point transverse motion of cold axial prefragments. A statistical planar reference, constructed with the same inertias, reproduces the complete orbital distribution exactly when its width is matched in each channel. Despite this equality, the cold and statistical ensembles predict substantially different conditional spin orientations. For the energetically selected \(^{252}\)Cf ensemble, the probabilities of obtuse spin angles at \(L>12\hbar\) are 15.3\% and 31.9\%, respectively. The corresponding conditional mean spin dot products change sign at 11.71 and 16.17 \(\hbar\). Archived interaction curvatures also yield the orbital scale of \(^{236}\)U and \(^{240}\)Pu without selection by spin agreement. Five fissioning systems are examined, with the limitations of incomplete and surrogate channel weights made explicit. The proposed conditional observable isolates information absent from orbital marginals and provides a quantitative test for microscopic joint spin distributions.
\end{abstract}
\end{frontmatter}
\section{Introduction}\label{introduction}

The generation of large fragment spins at small total angular momentum remains a central problem in nuclear fission. Nuclear collective models \cite{ref1,ref2,ref3} and microscopic calculations \cite{ref4,ref5} provide different interpretations of the relation between intrinsic and relative angular momenta. In particular, the relative motion acts as a reservoir of angular momentum in statistical descriptions \cite{ref6,ref7}. Our earlier cold-scission studies \cite{ref2,ref3} associate fragment spins and relative orbital momentum with ground-state transverse motion of deformed prefragments. In this picture the angular degrees of freedom need not be thermally populated. The measured spins of residual nuclei \cite{ref8}, however, are modified by neutron and photon emission \cite{ref9}; they do not directly determine the joint primary-spin distribution.

The orbital spectrum has a particular limitation: its width depends on the sum of the fragment spins and can be preserved while the fluctuations of their difference are changed. This is not remedied by determining the orbital scale accurately. Microscopic calculations of the joint distribution of the fragment spins and the relative orbital angular momentum already exist \cite{ref4,ref5}. The issue addressed here is how to use such a joint distribution to test the cold axial limit while controlling for the orbital marginal itself. We obtain a closed conditional law and a constructive comparison in which the full orbital marginal is identical for a ground-state and a statistical ensemble. This separates the present work from our earlier investigation of unconditional spin correlations \cite{ref3}.

\section{Coupled ground-state transverse motion}\label{coupled-ground-state-transverse-motion}

ChatGPT (OpenAI) assisted with the development and checking of the analysis scripts and mathematical expressions, and with plotting code. Numerical results are obtained from the specified model inputs and numerical routines (including the identified Monte Carlo checks), not from language-model-generated numerical data. The accompanying source code and input tables specify the computational procedure; no new microscopic event data were generated by the language model.

We consider two aligned axially symmetric prefragments at scission. Their small transverse rotations in one plane are described by \(\boldsymbol\theta=(\theta_1,\theta_2)^T\). The angular potential is expanded to second order. Eliminating overall rotation at zero total angular momentum gives

\begin{equation}
H=\tfrac12\mathbf p^T M^{-1}\mathbf p+\tfrac12\boldsymbol\theta^T K\boldsymbol\theta,\qquad K_{ij}=(\partial_i\partial_j V)_{\boldsymbol\theta=0}.\tag{1}
\end{equation}

\begin{equation}
M=\operatorname{diag}(I_1,I_2)-\frac{\mathbf i\mathbf i^T}{I_1+I_2+I_0},\qquad \mathbf i=(I_1,I_2)^T.\tag{2}
\end{equation}

Here \(I_0=\mu D^2\) is the orbital inertia, \(I_1,I_2\) are the intrinsic transverse inertias and \(D\) is the center separation. The two equivalent transverse planes are assumed independent. For strictly axial spheroids the twisting coordinate is cyclic; the collective free-rotor ground sector has zero longitudinal momentum \cite{ref1}. This does not exclude intrinsic longitudinal projections in a general many-body state. The cold hypothesis of our group \cite{ref2} also concerns nucleonic degrees of freedom; the oscillator calculation implements the angular ground-state assumption, not an independent proof of zero intrinsic excitation.

For positive-definite \(M,K\) the generalized eigenvectors satisfy \(Kv_\alpha=\omega_\alpha^2 Mv_\alpha\) and \(v_\alpha^TMv_\beta=\delta_{\alpha\beta}\). Their momentum covariance in either plane is

\begin{equation}
S=\frac{\hbar}{2}\sum_\alpha\omega_\alpha(Mv_\alpha)(Mv_\alpha)^T,\qquad 4SM^{-1}S=\hbar^2K.\tag{3}
\end{equation}

We use the numerical convention \(\hbar=1\) below: inertias in \(\hbar^2/\mathrm{MeV}\), stiffnesses in MeV/rad², spin lengths in \(\hbar\), and spin covariances in \(\hbar^2\). The transverse spin vectors \(\mathbf J_1,\mathbf J_2\) have independent identical component covariances \(S\). At zero total spin, \(\mathbf W=\mathbf J_1+\mathbf J_2=-\mathbf L\); for neutron-induced systems this is a small-entrance-spin approximation. In the exact ground-state spontaneous-fission limit of \(^{252}\)Cf it is the vector balance for the binary channel. Writing \(a_i=I_i/(I_1+I_2)\), define \(\mathbf p_b=a_2\mathbf J_1-a_1\mathbf J_2\). With \(\mathbf e=(1,1)^T\) and \(\mathbf z=(a_2,-a_1)^T\),

\begin{equation}
C_w=2\mathbf e^TS\mathbf e,\quad C_b=2\mathbf z^TS\mathbf z,\quad C_{wb}=2\mathbf e^TS\mathbf z.\tag{4}
\end{equation}

The orbital magnitude \(L=\lvert\mathbf W\rvert\) has a Rayleigh density, \(f(L\mid C_w)=2L\exp(-L^2/C_w)/C_w\), with \(\langle L^2\rangle=C_w\) and \(\langle L\rangle=\sqrt{\pi C_w}/2\). The widths reduce to \(I\hbar\omega\) for uncoupled modes. The shape of this density by itself does not identify a zero-temperature oscillator: a finite-temperature Gaussian momentum distribution produces the same radial form. Moreover, a yield mixture of Rayleigh densities depends on the channel distribution of \(C_w\) alone. The higher-moment ratio \(\langle L^4\rangle/\langle L^2\rangle^2=2\langle C_w^2\rangle/\langle C_w\rangle^2\geq2\) measures width heterogeneity, not the temperature directly.

\section{Orbital-conditioned test}\label{orbital-conditioned-test}

Let \(v=\mathbf e^TS\mathbf e\), \(b=(S_{11}+S_{12})/v\) and \(t=\det S/v\). Conditioning a Gaussian spin pair on its vector sum yields

\begin{equation}
\mathbf J_1=b\mathbf W+\boldsymbol\varepsilon,\qquad \mathbf J_2=(1-b)\mathbf W-\boldsymbol\varepsilon,\tag{5}
\end{equation}

where the independent residual \(\boldsymbol\varepsilon\) has zero mean and variance \(t\) in each transverse direction. In mode coordinates, \(b=a_1+C_{wb}/C_w\) and

\begin{equation}
C_{b\mid w}=2t=C_b-C_{wb}^2/C_w.\tag{6}
\end{equation}

Thus \(C_{b\mid w}\) is the bending width that remains after the component predictable from wriggling has been removed. The orbital distribution is insensitive to it. In contrast, the conditional spin second moments give

\begin{equation}
\begin{aligned}
D(L)&\equiv\langle\mathbf J_1\cdot\mathbf J_2\mid L\rangle=b(1-b)L^2-2t,\\
\langle J_1^2-J_2^2\mid L\rangle&=(2b-1)L^2.
\end{aligned}\tag{7}
\end{equation}

Within one fixed channel, the latter identity determines \(b\) at \(L>0\), and the former determines \(t\). Hence \(C_b\) and \(C_{wb}\) can be tested using joint second moments and the orbital width, rather than inferred from the orbital marginal alone. For \(0<b<1\), \(D(L)\) vanishes at \(L_*=[2t/(b(1-b))]^{1/2}\). The change of sign is a consequence of conditioning on the vector sum and is not unique to cold scission. Its location and the magnitude of the residual bending width are the discriminants.

The sign of the individual spin dot product is negative if \(\lvert\mathbf J_1-\mathbf W/2\rvert^2>L^2/4\). Consequently, if \(\overline F_{2,\lambda}\) denotes the survival function of a noncentral chi-square distribution with two degrees of freedom and noncentrality \(\lambda\),

\begin{equation}
q(L)\equiv\Pr(\varphi>90^\circ\mid L)=\overline F_{2,\lambda}\left(\frac{L^2}{4t}\right),\quad \lambda=\frac{(b-1/2)^2L^2}{t}.\tag{8}
\end{equation}

At \(L=0\) the limiting probability is unity for nondegenerate \(S\). Integrating over the Rayleigh density gives \((1-\rho)/2\), where \(\rho=S_{12}/\sqrt{S_{11}S_{22}}\). This identity provides an independent numerical check. For a mixture of channels, the weight conditional on \(L\) is \(w_i(L)=w_i f_i(L)/\sum_j w_j f_j(L)\), not the unconditional yield \(w_i\). We use these posterior weights for both \(D\) and \(q\), and integrate the joint density over finite orbital intervals for binned results.

The reference ensemble is defined constructively. For the same channel, classical planar equipartition gives \(S_{\mathrm{st}}=T_i M\) with \(T_i=v/(\mathbf e^TM\mathbf e)\), in energy units. Its entire \(L\) density is identical to that of Eq. (3), since \(\mathbf e^TS_{\mathrm{st}}\mathbf e=v\). The matching is per channel, not a global temperature fit, and the reference is not a new FREYA simulation. The orbital equality persists for arbitrary common yields and bins. It is an exact control of the marginal, not a prediction by a statistical model constrained independently by excitation energy. In general, \(b\) and \(t\) are different. In particular \(C_{wb}=0\) in this statistical reference and \(C_{b\mid w}=2T_i I_b\), with \(I_b=I_1I_2/(I_1+I_2)\). The ground-state conditional width depends on both inertia and potential curvature. This is the operational distinction we test.

\section{Input configurations and orbital distributions}\label{input-configurations-and-orbital-distributions}

We use the archived direct-potential calculation for the nominal compound nuclei \(^{233}\)Th, \(^{236}\)U, \(^{239}\)U, \(^{240}\)Pu and \(^{252}\)Cf, corresponding to \(^{232}\)Th(n,f), \(^{235}\)U(n,f), \(^{238}\)U(n,f), \(^{239}\)Pu(n,f) and \(^{252}\)Cf(sf). For the uranium and plutonium systems used in the AMPLIFI comparison \cite{ref10}, 167 and 160 of the 191 and 206 complementary even-even pairs have usable geometry and curvatures, respectively; 62 and 71 of those have positive stored yields. The remaining zero or absent weights cannot be interpreted as physical zero yields. These positive-weight sets are not filtered by agreement of fragment spins. The inherited geometry was not adjusted to the orbital points of Ref. \cite{ref4}, although independence from earlier spin calibration is not established.

The potential implementation follows the deformation-energy prescription motivated by Ref. \cite{ref11}: \(U_i=7\nu_i+3\) MeV and \(F_i(\beta_{\mathrm{sc}})-F_i(\beta_{\mathrm{eq}})=U_i\), with \(F=c_2\beta^2+c_3\beta^3\), \(x=Z^2/(45A)\), \(c_2=16A^{2/3}0.4(1-x)(2/3)^2\) MeV and \(c_3=-16A^{2/3}0.0381(1-2x)(2/3)^3\) MeV. Equilibrium deformation inputs use FRDM(2012) \cite{ref12}. Volume-consistent spheroidal shapes use a diffuse density normalized to \(A\) (\(\rho_0=0.16\) fm\(^{-3}\), diffuseness 0.55 fm). Rigid-body transverse inertias are \(I_i=m_i(b_i^2+c_i^2)/5\), where \(b_i,c_i\) here denote semiaxes, not the conditional coefficient in Eq. (5). The potential uses Coulomb folding of uniform charge spheroids and local isoscalar SkM* density terms, not the complete time-dependent Skyrme functional. Angular Hessians are obtained by central differences with Richardson refinement (step 0.02 rad, spatial grids 0.35 and 0.30 fm). No fixed modal energies are imported from our previous correlation study.

For \(^{233}\)Th, \(^{239}\)U and \(^{252}\)Cf, the residual isotope lists and individual evaluated yields of Wilson et al.~\cite{ref8} define candidate primary channels. We impose complementary charges, total neutron loss \(0\leq N\leq8\), and enumerate all allocations \(n_1+n_2=N\) with surrogate weights \(Y_1Y_2\binom{N}{n_1}2^{-N}\). The induced cases use the reported mean incident energy of 1.9 MeV. These weights are not measured coincidences. The primary covariance is calculated from the archived potential in each of the 512 candidate channels, without using the measured spin to set its width. The baseline uses a surface gap of 1.5 fm. Because part of this population violates the assigned energy budget, we also use the inner branch of \(V_N(D)+V_C(D)=Q-U_1-U_2\) with AME2020 masses \cite{ref13}. It retains 145/154, 189/208 and 118/150 angularly stable solutions, representing 96.78\%, 73.35\% and 65.63\% of the respective surrogate weights. Zero-point and radial kinetic energies are not yet included self-consistently in that equation. We therefore call it the energy-branch variant, not an exact energy-conserving fission model. The two geometries are reported separately.

\begin{figure}[htbp]
\centering
\includegraphics[width=0.98\linewidth,height=0.65\textheight,keepaspectratio]{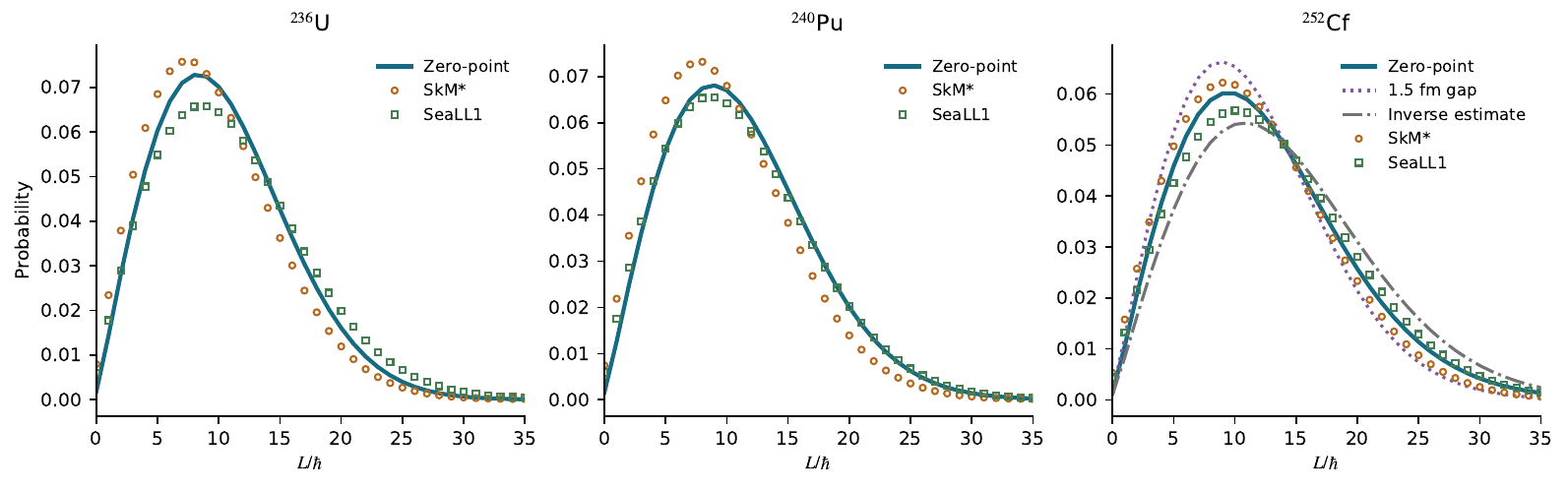}
\caption{Orbital probabilities integrated over unit-width bins, compared with the digitized SkM* and SeaLL1 points of Ref. \cite{ref4}. For Cf the energy branch, fixed gap, and earlier spin-based inverse reconstruction are distinguished. The statistical reference at matched width lies exactly on the cold curve and is not plotted separately. Plotting code was prepared with assistance from ChatGPT (OpenAI); curves and markers are based on the stated numerical inputs.}
\end{figure}

\begin{table}[htbp]
\centering
\caption{Orbital scale from archived direct curvatures (B: baseline; E: energy branch). Only positive-weight channels enter the averages. TV compares normalized probabilities on integer bins 0--40 to Ref. \cite{ref4}; a dash denotes no reference. \(C_w\) is in \(\hbar^2\), \(\langle L\rangle\) in \(\hbar\).}
\small
\begin{adjustbox}{max width=\linewidth}
\begin{tabular}{lccccc}
\toprule
Nucleus / variant & Channels & \(C_w\) & \(\langle L\rangle\) & TV SkM* (\%) & TV SeaLL1 (\%) \\
\midrule
\textsuperscript{233}Th / B & 154 & 138.21 & 10.38 & -- & -- \\
\textsuperscript{233}Th / E & 145 & 181.44 & 11.83 & -- & -- \\
\textsuperscript{236}U / B & 62 & 138.31 & 10.42 & 6.74 & 5.36 \\
\textsuperscript{239}U / B & 208 & 155.74 & 11.02 & -- & -- \\
\textsuperscript{239}U / E & 189 & 202.74 & 12.49 & -- & -- \\
\textsuperscript{240}Pu / B & 71 & 159.12 & 11.16 & 8.66 & 2.35 \\
\textsuperscript{252}Cf / B & 150 & 168.08 & 11.44 & 3.15 & 9.32 \\
\textsuperscript{252}Cf / E & 118 & 206.36 & 12.59 & 4.14 & 3.23 \\
\bottomrule
\end{tabular}\end{adjustbox}
\end{table}

As in the original work, the bins are obtained by differencing \(\exp(-L^2/C_w)\) at their edges and then averaging. The 41 markers in each curve of Ref. \cite{ref4} were previously extracted from its vector graphics; we reuse these data rather than interpret the legend values as arithmetic means. The direct U and Pu results agree in scale without selecting by spin agreement. The Cf comparison depends strongly on geometry. Moreover, using bin boundaries halfway between successive quantum magnitudes \(\sqrt{\Lambda(\Lambda+1)}\) changes the U-236 TV values to 3.34\% and 7.35\% and the Cf energy-branch values to 2.23\% and 5.32\% for SkM* and SeaLL1, respectively. Neither binning is an exact quantum projection; the ordering of reference functionals is not robust. The old inverse reconstruction from post-neutron spins (using an effective mean decrement 1.23 \(\hbar\)/neutron and transferred \(\rho=0.15973\)) gave 11.81, 12.78 and 13.97 \(\hbar\) for Th, U-239 and Cf. It remains a conditional comparison, not an independent calculation. The direct energy-branch results are 11.83, 12.49 and 12.59 \(\hbar\). Their proximity for the first two systems should not be read as a validation of the surrogate weights.

\begin{figure}[htbp]
\centering
\includegraphics[width=0.98\linewidth,height=0.65\textheight,keepaspectratio]{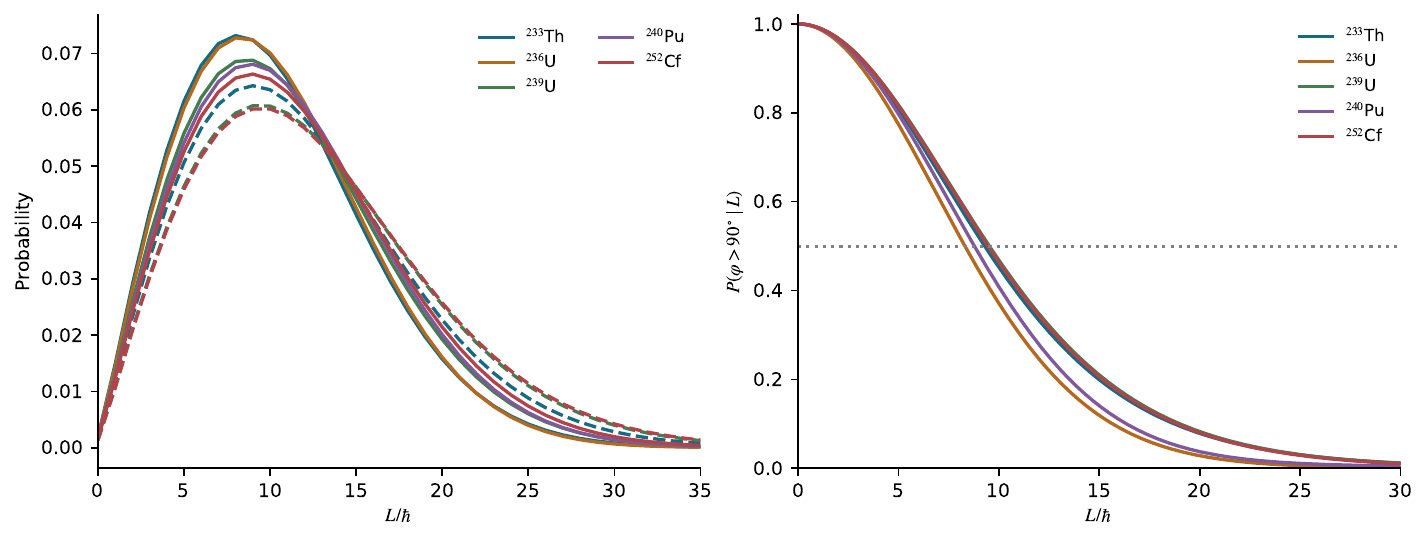}
\caption{Left: orbital distributions of the five systems (solid: baseline; dashed: energy branch). Right: cold-model probability of an obtuse angle conditional on the orbital magnitude; the energy branch is used for Th, U-239 and Cf. The change with orbital selection is predicted, not fitted. Plotting code was prepared with assistance from ChatGPT (OpenAI); curves and markers are based on the stated numerical inputs.}
\end{figure}

\section{Discriminating at identical orbital distributions}\label{discriminating-at-identical-orbital-distributions}

Equation (3) was independently diagonalized for all 839 baseline and 452 energy-branch solutions (not independent events). The maximal elementwise covariance difference from the stored matrices is \(7.11\times10^{-14}\hbar^2\). For both ensembles Eq. (8) was integrated for each configuration using 96-point Gauss--Laguerre quadrature; the integrated probabilities agreed with \((1-\rho)/2\) within \(10^{-8}\). A conditional Monte Carlo test with \(5\times10^5\) samples for channel 38 of U-236 at \(L=10\hbar\) gave 0.38376, compared with 0.38445 from Eq. (8). Normalization and the identity in Eq. (6) were also checked. The numerical orbital probabilities of the paired ensembles agree to better than \(10^{-13}\) in every bin.

The reference temperatures needed to match the channel widths average 0.93--1.02 MeV in the baseline and 1.15--1.26 MeV in the energy branch. These are effective matching scales, not thermometers. In the latter branch, the cold residual bending widths are 31.61, 33.88 and 33.84 \(\hbar^2\) for Th, U-239 and Cf, whereas their matched reference values are 49.85, 57.26 and 59.52 \(\hbar^2\). The smaller conditional width of the ground state yields an earlier change in preferred orientation. The threshold in Table 2 is the numerical zero of the \emph{mixture} \(D(L)\), not a yield average of individual \(L_*\). In all selected mixtures the zero lies in a range where the orbital density is appreciable.

\begin{table}[htbp]
\centering
\caption{Conditional diagnostic with identical orbital distributions. The energy branch is used for Th, U-239 and Cf. C and S denote cold and orbital-matched statistical ensembles. Probabilities are in percent; \(L_0\) is in \(\hbar\). The low and high columns are integrated over orbital selections, not values evaluated at the endpoints.}
\small
\begin{adjustbox}{max width=\linewidth}
\begin{tabular}{lcccc}
\toprule
Nucleus & \(P_{\mathrm{obt}}\) C/S & \(L<8\) C/S & \(L>12\) C/S & \(L_0\) C/S \\
\midrule
\textsuperscript{233}Th & 43.03 / 55.43 & ... \\
\textsuperscript{236}U & 42.34 / 55.07 & ... \\
\textsuperscript{239}U & 41.63 / 55.24 & ... \\
\textsuperscript{240}Pu & 41.67 / 55.06 & ... \\
\textsuperscript{252}Cf & 40.98 / 55.10 & ... \\
\bottomrule
\end{tabular}\end{adjustbox}
\end{table}

\begin{figure}[htbp]
\centering
\includegraphics[width=0.98\linewidth,height=0.65\textheight,keepaspectratio]{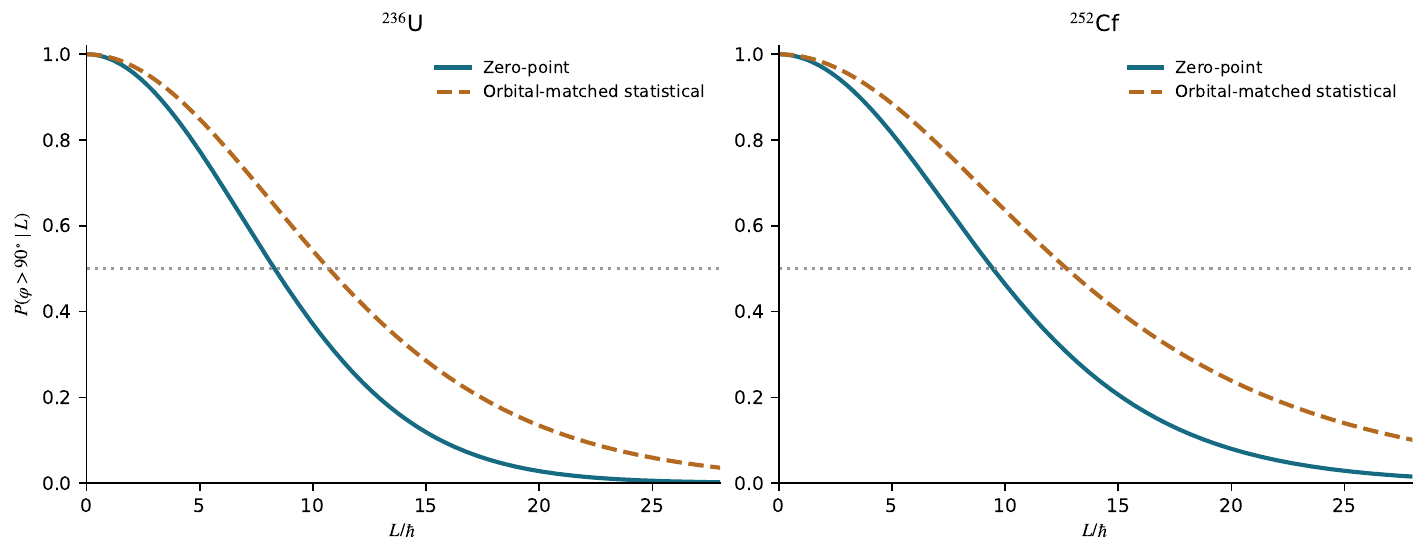}
\caption{Cold and statistical conditional obtuse-angle probabilities for U-236 and Cf-252. The two ensembles in each panel have the same complete orbital distribution and the same channel weights. The difference is not an orbital-scale effect. Plotting code was prepared with assistance from ChatGPT (OpenAI); curves and markers are based on the stated numerical inputs.}
\end{figure}

For Cf the high-orbital selection contains 47.82\% of the energy-branch surrogate population. The conditional probability differs by 16.62 percentage points in this subset despite identical orbital marginals. At fixed gap the corresponding probabilities are 12.85\% and 28.25\%, a difference of 15.40 points. The effect therefore survives these two geometry prescriptions, although their orbital scales and supports differ. We do not interpret this as a quantified theoretical uncertainty. The same separation is present in U and Pu, where the weights and geometry are held fixed.

The updated microscopic projection \cite{ref5} reports approximately 53\% obtuse angles for U-236 and Cf, rather than the earlier strong preference reported in Ref. \cite{ref4}. The smoothed curves extracted from Fig. 3 of Ref. \cite{ref5} give 52.06\% and 52.23\% after normalizing the continuous part; the isolated 180° point has no available probability mass in that extraction. The unconditional cold probabilities remain lower, whereas the orbital-matched reference has a larger obtuse fraction. This does not establish that the microscopic dynamics is thermal. A quantum angle obeys \(\cos\varphi=[\Lambda(\Lambda+1)-J_1(J_1+1)-J_2(J_2+1)]/[2\sqrt{J_1(J_1+1)J_2(J_2+1)}]\) for nonzero spins and must respect the angular-momentum triangle. The conditional test can be applied directly to a microscopic triple distribution by summing it over the obtuse-angle subset at each \(\Lambda\), excluding undefined zero-spin angles and reporting their weight. Marginal curves cannot supply those conditional data. We do not claim that such a quantum projection or an experimental event-level test has been performed here.

\section{Discussion and conclusion}\label{discussion-and-conclusion}

The orbitally matched comparison is not intended to replace statistical transport \cite{ref6,ref7,ref14}, time-dependent collective or microscopic models \cite{ref15,ref16,ref17,ref18}, or the complete joint quantum projection \cite{ref5}. A conditional increase of positive spin alignment with \(L\) is largely kinematic. The distinctive prediction is the magnitude of the conditional bending width and the position of the zero of the conditional spin dot product at identical orbital scale. In an isotropic Gaussian pair, all three second moments (two intrinsic and the orbital) fix the covariance; our proposal is especially useful when the joint moments are accessible by channel or by orbital gate. A realistic three-dimensional or non-Gaussian distribution can violate the quadratic relations in Eq. (7), supplying an additional check of the closure rather than evidence for a new fitted mode.

Several limitations remain. The direct cold covariance overestimates the mean heavy-fragment spin relative to the archived AMPLIFI distributions, most notably for Pu-240 (7.46 versus 4.48 \(\hbar\) on the weighted sample). Good orbital agreement is not sufficient to validate the intrinsic-spin model. The post-neutron comparison for the three energy-branch systems at an assumed decrement of 1.23 \(\hbar\)/neutron has unweighted RMS residuals 1.32, 1.08 and 1.34 \(\hbar\) against the 29, 32 and 27 accessible isotope means; it is not an event-by-event cascade. A finite entrance spin, longitudinal intrinsic momenta, triaxiality, post-scission torques and the spin-parity selection can modify the conditional law. Ref. \cite{ref5} reports nonzero longitudinal projections, and recent work on the role of geometry, angular quantum motion and pair breaking \cite{ref15,ref16,ref17,ref18} makes the ideal cold axial sector a stringent restriction. In particular, \(P(K)=\delta(K)\) in the strict even-even collective axial ground sector is another independent test. A nonzero intrinsic projection cannot be equated automatically with a thermally excited twisting oscillator.

The experimental prospect is to compare jointly constrained primary spin and orbital observables in the same mass, charge, kinetic-energy and entrance-spin class, using a cascade and detector response to connect to prompt photon correlations \cite{ref19}. At present the proposed test is most directly implementable with microscopic or transport event distributions. It adds a specific discriminating observable to the existing studies of spin directions. The new result is not the first calculation of the orbital spectrum or of an opening-angle distribution; it is the exact orbital-matched construction, the analytical conditional bending-width diagnostic and its five-system evaluation. We find that the absolute orbital scale can be described by a compact cold transverse model, but that this scale alone is insufficient to identify spin generation. Orbital-conditioned spin correlations retain precisely the information that the orbital marginal loses.

The common archived matrices and ground-state baseline are also used in companion studies of the correlation-sign criterion and finite-occupation crossover. The present analysis adds the channelwise orbital-matched statistical control and conditional bending-width diagnostic; the common baseline is not an independent replication.

\textbf{Data availability.} The accompanying computational material supplies the archived input matrices, the complete new Python calculations and conditional curves, an independent Wolfram Language implementation and numerical checks. The present analysis re-diagonalizes the stored curvatures; it does not repeat all potential integrals or perform a quantum projection. The Wolfram implementation has not been executed because a Wolfram kernel is unavailable.

\section*{Acknowledgments}
This work was supported by the Russian Science Foundation under Grant No. \href{https://www.rscf.ru/upload/iblock/baf/99vu3fqix0zcid15a6ducl73rrh3gyp3.pdf}{25-22-00697}.
\section*{Declaration of generative AI and AI-assisted technologies in the manuscript preparation process}
\href{https://chatgpt.com/}{ChatGPT} (OpenAI; GPT-6.2 was used for final preparation) was used to assist with mathematical derivations and checks, numerical analysis, Python and Wolfram Language code development, preparation of data-derived plots, literature organization, English translation, and language editing. The authors have reviewed the manuscript and take full responsibility for its content, including the scientific claims and conclusions.

\end{document}